\documentclass[sigconf,noacm]{acmart}
\usepackage{soul,tikz,subfig,xspace,siunitx}
\usepackage{flushend}
\usetikzlibrary{arrows.meta,positioning}
\AtBeginDocument{}
\setcopyright{none}

\renewcommand\footnotetextcopyrightpermission[1]{}

\graphicspath{{figs/}}

\newcommand{\para}[1]{\textit{\textbf{#1}} }
\newcommand{\Sect}[1]{Sec.~\ref{#1}}
\newcommand{\Fig}[1]{Fig.~\ref{#1}}

\newcommand{\Eqn}[1]{Eqn.~\ref{#1}}

\newcommand{\PBox}[1]{\vspace*{.05cm}\noindent\fbox{\parbox{.98\columnwidth}{\vspace*{.05cm}{#1}}}\vspace*{.05cm}}

\begin{document}

\title[From VLA to WAM: Rethinking Hardware Architecture Design for Embodied AI]{From VLA to WAM: Rethinking Hardware Architecture Design for Embodied AI}

\makeatletter
\let\@authornotemark\relax
\renewcommand{\@mkauthors}{%
 \global\setbox\mktitle@bx=\vbox{%
  \unvbox\mktitle@bx
  {\centering\normalfont\normalsize
  
Zeyu Guo\textsuperscript{\ensuremath{1}}, He Zhu\textsuperscript{\ensuremath{1}}, Yihang Fu\textsuperscript{\ensuremath{1}}, Yilai Chen\textsuperscript{\ensuremath{1}}, Hao Lou\textsuperscript{\ensuremath{1}},  Zihan Liu\textsuperscript{\ensuremath{1,2}}, Anbang Wu\textsuperscript{\ensuremath{1,\dagger}}, Han Zhao\textsuperscript{\ensuremath{1,\dagger}}, \par
Tianrui Ma\textsuperscript{\ensuremath{3}},Yuhui Hao\textsuperscript{\ensuremath{3}}, Yiming Gan\textsuperscript{\ensuremath{3}}, Yinhe Han\textsuperscript{\ensuremath{3}}, Quan Chen\textsuperscript{\ensuremath{1}},  Jingwen Leng\textsuperscript{\ensuremath{1,2}}, Yu Feng\textsuperscript{\ensuremath{1,2,\dagger}}, Minyi Guo\textsuperscript{\ensuremath{1,2}}\par

  \vskip3pt
  \small
  \textsuperscript{1}Shanghai Jiao Tong University;
  \textsuperscript{2}Shanghai Qi Zhi Institute;
  \textsuperscript{3}ICT, Chinese Academy of Sciences\par
  \vskip2pt
  \textsuperscript{\ensuremath{\dagger}}Corresponding authors.\par}
  \vskip5pt
 }}
\makeatother

\begin{abstract}

Embodied AI is emerging as a key enabler of intelligent systems that interact with the physical world.
As embodied AI evolves from vision-language-action (VLA) models to world-action models (WAMs), an important architectural question arises: which hardware architecture could remain effective as these workloads evolve?

In this paper, we characterize six VLAs and nine WAMs on two generations of mobile SoCs, Nvidia Jetson AGX Orin and Thor.
Despite their diverse inference workflows, both model families exhibit predominantly memory-bound execution due to limited weight reuse in their dominant matrix multiplications.
We further reveal that the asymmetric scaling of embodied AI models and hardware architectures is likely to exacerbate this memory bottleneck.
Moreover, emerging optimizations that exploit temporal correlations can reduce computation yet increase memory traffic, potentially degrading inference performance.
Based on these findings, we revisit four architectural alternatives.
We argue that hybrid-bonded 3D integration offers a promising architectural direction for future embodied AI systems by combining high compute throughput with scalable, energy-efficient memory bandwidth.

\end{abstract}

\maketitle

\pagestyle{plain}
\thispagestyle{plain}

\section{Introduction}
\label{sec:intro}

A long-standing goal of artificial intelligence (AI) is to build smart robots that can perform various tasks in daily environments~\cite{kaelbling2020foundation,li2023behavior,fu2025mobile}.
Recent advances in foundation models have brought embodied AI closer to this goal by enabling a single policy to generalize across tasks and environments~\cite{firoozi2025foundation, kim2025openvla, black2025pi05}.
Central to this progress are vision-language-action (VLA) models, which translate visual observations and natural language instructions into robot actions~\cite{kim2025openvla, black2025pi05, shukor2025smolvla}.
More recently, world-action models (WAMs) extend this paradigm by jointly predicting robot future actions and their interactions with the physical world~\cite{bi2026motus,kim2026cosmos,li2026causal,ye2026world}.

In closed-loop operation, inference latency limits how quickly a robot can respond to changes in its surroundings~\cite{wen2026vlalagbench, wu2026vlahil}.
We measure the performance of 15 state-of-the-art embodied AI workloads in \Sect{sec:ch}. 
On an Nvidia Jetson AGX Thor~\cite{thorsoc}, the inference latency varies over two orders of magnitude, from less than 100~ms for SmolVLA~\cite{shukor2025smolvla} to over 2$\times10^4$~ms for DreamZero~\cite{ye2026world}.
Even the fastest model exceeds the latency budget required for real-time control~\cite{liu2026deltoris}.
Thus, accelerating embodied AI inference is critical.

Prior work has identified memory bandwidth as a major bottleneck in generating actions with conventional VLAs~\cite{jung2027beyond, vishwanathan2026characterizing}.
As WAMs take on the additional work of predicting world dynamics, \emph{will computation overtake memory access as the bottleneck?}
To answer this, we characterize six VLAs and nine WAMs on two recent mobile SoCs, Nvidia Jetson AGX Orin~\cite{orinsoc} and Thor~\cite{thorsoc}.
We find that both VLAs and WAMs are memory-bound, especially on Thor.

\para{Bottlenecks.}
To understand their memory-bound nature, we first identify the main bottlenecks, the vision and action backbones, which together take 69.1\% of the inference latency on average (\Sect{sec:ch}).
Within these backbones, general matrix multiplications (GEMMs) between activations and model weights account for over two-thirds of the execution time.
Our roofline analysis further reveals that both backbones are mainly memory-bound, especially on Thor.
Even stages that are compute-bound on Orin can become memory-bound on Thor.
This growing memory bottleneck leaves much of the available compute capacity underutilized.
We show that the tensor pipeline activity in the action backbone decreases from 26.1\% on Orin to 12.8\% on Thor.

\para{The Growing Memory Wall.}
We next investigate why the dominant GEMMs in VLAs and WAMs are memory-bound (\Sect{sec:mem}).
The key reason is the limited reuse of model weights.
We show that each weight is reused across the input tokens in an activation-weight GEMM.
However, VLAs and WAMs typically process short token sequences, limiting the amount of reuse per weight.

We further identify that this mismatch is likely to grow as both models and hardware evolve.
On the model side, while recent models already exceed ten billion parameters, action token lengths often remain the same.
Thus, larger models introduce more weight traffic with little improvement in weight reuse.
On the hardware side, from Jetson TX1~\cite{franklin2015jetson} to Thor~\cite{thorsoc}, peak dense 16-bit floating-point throughput has grown by $222.2\times$, whereas memory bandwidth has grown by only $10.7\times$.
As a result, future hardware will require increasingly more weight reuse to sustain its compute throughput, further exacerbating the memory wall of embodied AI.

\para{Revisit Algorithmic Optimizations.}
We then revisit three mainstream algorithmic optimizations, attention sparsity, quantization, and temporal correlations, in light of this growing gap (\Sect{sec:opti}).
We show that only leveraging temporal correlations can potentially eliminate redundant compute in the dominant GEMMs via differential computing.
However, this still requires fetching all model weights, plus extra previous activations, to reconstruct the inputs for nonlinear operations.
On existing SoCs, the extra reads could make inference \emph{slower} even as the overall computation decreases.

\para{Architectural Implications.}
With increasingly high bandwidth demand, we further examine different architectural design choices (\Sect{sec:arch}).
One way around the off-chip bandwidth bottleneck of conventional 2D SoCs is to move computation into DRAM.
However, the operational intensity of VLAs and WAMs can overwhelm the limited compute resources available near each DRAM bank.
The same GEMM can thus be compute-bound on a near-bank processing-in-memory (PIM) architecture.
Placing high-bandwidth memory (HBM) alongside a dedicated logic die preserves compute capacity, but the die perimeter and the device power budget limit how much bandwidth this approach can deliver.
Therefore, we argue that stacking DRAM directly on a dedicated logic die through hybrid bonding~\cite{li2025h2llm, bai2020stacked} best meets these competing demands.
Short hybrid bondings across the die enable the memory interface to scale with die area while reducing the data traffic energy.

We make the following contributions.
\begin{itemize}
    \item We characterize six VLAs and nine WAMs on two generations of mobile SoCs and identify memory-bound activation-weight GEMMs as a main bottleneck across models.
    \item We reveal how asymmetric model and hardware scaling exacerbates the memory wall of embodied AI.
    \item We show that exploiting temporal correlations can reduce computation yet increase memory traffic.
    \item We identify hybrid-bonded 3D integration as a promising architecture for embodied AI inference.
\end{itemize}
\section{Background}
\label{sec:bg}

In this section, we first introduce two important model paradigms in embodied AI, VLA and WAM, in \Sect{sec:bg:history}.
We then explain their inference workflows in \Sect{sec:bg:workflow}.

\subsection{From VLA to WAM}
\label{sec:bg:history}

Recent advances in foundation models~\cite{brown2020language, agarwal2025cosmos} have driven the rapid evolution of embodied AI, enabling robots to perform complex tasks in diverse physical environments~\cite{firoozi2025foundation}.
Building upon LLMs, VLA models emerged to translate multi-modal understanding into robotic actions~\cite{ma2026survey, xu2025anatomy}.
Recently, WAMs further extend this paradigm by incorporating world modeling into action generation~\cite{wang2026world, lu2026world}.
We next review the development of these two model paradigms.

\para{Vision-Language-Action Models.}
VLAs integrate multi-modal perception, semantic understanding, and action generation into a unified learning framework~\cite{ma2026survey, xu2025anatomy}.
Early efforts, e.g., RT-2~\cite{zitkovich2023rt} and OpenVLA~\cite{kim2025openvla}, leverage knowledge acquired from large VLM pretraining to improve robotic generalization.
Later, $\pi_{0.5}$~\cite{black2025pi05}, GR00T N1~\cite{bjorck2025groot}, and SmolVLA~\cite{shukor2025smolvla} further advance the efficiency and generalization across multi-embodiment and open-world tasks.
Despite these advances, VLAs often predict actions based on observed current states and instructions, without explicitly modeling how the physical world evolves under robot interventions~\cite{wang2026world, lu2026world}.

\begin{figure}[t]
    \centering
    \includegraphics[width=\columnwidth]{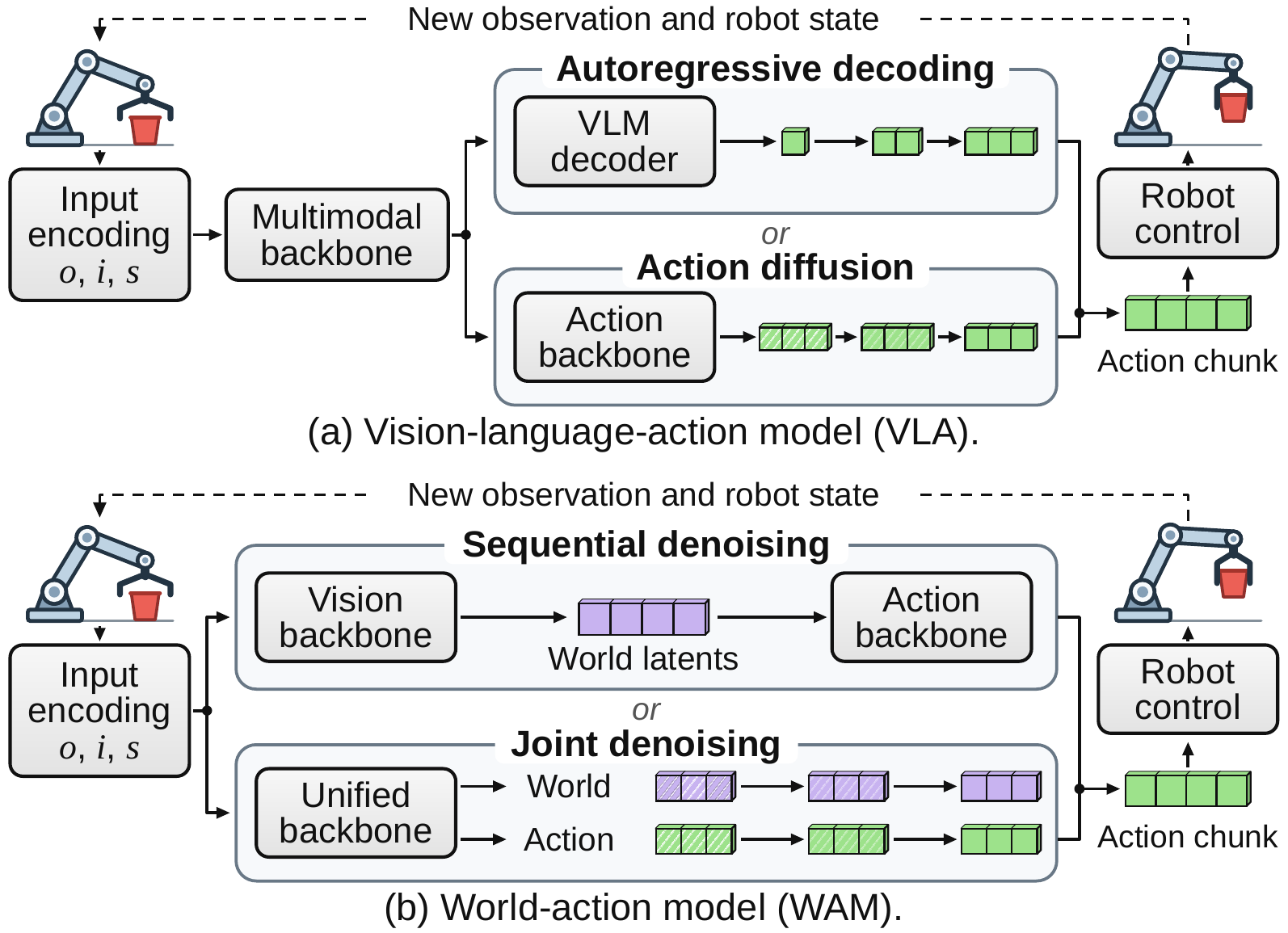}
    \caption{Inference workflows of (a) VLAs and (b) WAMs.
    VLAs decode action tokens auto-regressively or denoise an entire action chunk via diffusion.
    WAMs denoise future world latents (purple) and actions (green) sequentially or jointly.
    Fading stripes indicate progressive denoising.}
    \label{fig:workflow}
\end{figure}

\para{World-Action Models.}
In contrast, WAMs incorporate the ability to predict how the physical world evolves to guide action generation~\cite{wang2026world,lu2026world}.
Early efforts explored the use of visual prediction for robotic policy learning.
For instance, UniPi~\cite{du2023learning} and GR-1~\cite{wu2024unleashing} explored video prediction for robotic policy learning.
Meanwhile, advances in large-scale video generation and world modeling~\cite{wan2025wan,hunyuanworld2025tencent,lingbot-world} have enabled increasingly realistic predictions of complex physical environments.
Building on these advances, recent WAMs~\cite{bi2026motus,kim2026cosmos,li2026causal,ye2026world} integrate predictive world modeling with action generation to capture the relationship between robot actions and their physical consequences.

The emergence of WAMs shows a growing shift from observation-based action prediction towards the integration of world modeling and action generation.
We next show their inference workflows.

\subsection{Inference Workflows of VLAs and WAMs}
\label{sec:bg:workflow}

Both VLAs and WAMs operate in a closed-loop manner, continuously interacting with the physical environment through perception and action execution.
At each inference, the model receives multi-modal inputs, including visual observations $\mathbf{o}$, language instructions $\mathbf{i}$, and robot states $\mathbf{s}$, and generates a sequence of executable actions $\mathbf{a}$, a.k.a. an action chunk.
Each time, the robot often executes all generated actions before acquiring new observations.
\Fig{fig:workflow} shows the workflow differences between VLAs and WAMs.

\para{VLA Workflow.}
The inference workflow of a typical VLA consists of three stages: input encoding, multi-modal understanding, and action generation (\Fig{fig:workflow}a).
First, visual observations $\mathbf{o}$ and language instructions $\mathbf{i}$ are encoded into visual and textual tokens, respectively.
These tokens are then fused by a multimodal backbone, typically a pretrained VLM, to extract task-relevant representations.
Based on these representations, robot actions are predicted either directly by the multimodal backbone or through a dedicated action model.
Existing VLAs primarily adopt two inference paradigms: autoregressive generation and diffusion-based generation.
The former~\cite{zitkovich2023rt, kim2025openvla} iteratively generates discrete tokens through next-token prediction, whereas the latter~\cite{chi2023diffusion, liu2025rdt, black2025pi} generates continuous action chunks by iteratively refining noisy actions across multiple diffusion timesteps.

\para{WAM Workflow.}
Compared with VLAs, WAMs incorporate predictive world modeling into the inference workflow to predict the future world evolution and guide action generation (\Fig{fig:workflow}b).
Similar to VLAs, WAMs first encode multi-modal inputs into tokens.
These tokens then condition world modeling and action generation, which can be implemented as separate modules~\cite{bi2026motus, ma2026dit4dit} or integrated into a unified generative backbone~\cite{kim2026cosmos, ye2026world}.
Depending on the model architecture, world modeling and action generation can be performed sequentially or concurrently.
Unlike VLAs that adopt diverse inference paradigms, WAMs commonly adopt diffusion-based generation~\cite{zhu2025unified, wang2026world, lu2026world}.
During inference, future world representations and robot actions can be generated through iterative refinement across multiple diffusion timesteps.

\section{Workload Characterizations}
\label{sec:ch}

Given the diverse inference workflows of VLAs and WAMs, we quantitatively characterize their performance bottlenecks on two representative mobile SoCs, Nvidia Jetson AGX Orin~\cite{orinsoc} and Jetson AGX Thor~\cite{thorsoc}.
To minimize the impact of implementation inefficiencies and runtime overheads on our characterization, we optimize model inference using CUDA Graphs~\cite{gray2019getting} and \texttt{torch.compile}.

\subsection{Inference Latency}
\label{sec:ch:latency}

\begin{figure}[t]
    \centering
    \includegraphics[width=1\columnwidth]{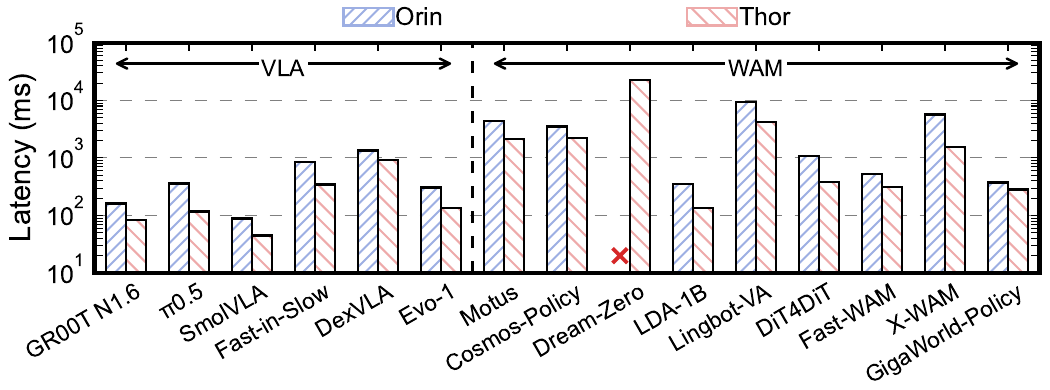}
    \caption{The per-inference latency of 15 VLA and WAM models~\cite{nvidia2025groot16, black2025pi05, shukor2025smolvla, chen2025fast, wen2025dexvla, lin2025evo, bi2026motus, kim2026cosmos, ye2026world, lyu2026lda, li2026causal, ma2026dit4dit, yuan2026fast, guo2026unified, ye2026gigaworld} on two off-the-shelf Nvidia SoCs, Orin~\cite{orinsoc} and Thor~\cite{thorsoc}. The red cross shows unavailable results for Dream-Zero on Orin due to out-of-memory (OOM).}
    \label{fig:absolute_latency}
\end{figure}

\Fig{fig:absolute_latency} shows the inference latency of 15 representative embodied AI models on two commercial NVIDIA edge SoCs, Jetson AGX Orin~\cite{orinsoc} and Jetson AGX Thor~\cite{thorsoc}.
We include six VLAs~\cite{nvidia2025groot16, black2025pi05, shukor2025smolvla, chen2025fast, wen2025dexvla, lin2025evo} and nine WAMs~\cite{bi2026motus, kim2026cosmos, ye2026world, lyu2026lda, li2026causal, ma2026dit4dit, yuan2026fast, guo2026unified, ye2026gigaworld}.
Across different models, the inference latency varies by more than two orders of magnitude, ranging from tens of milliseconds to over a second on Thor.
For instance, SmolVLA~\cite{shukor2025smolvla} takes less than 100~ms on both devices while DreamZero~\cite{ye2026world} takes over 2$\times 10^4$~ms.

In general, WAMs exhibit higher inference latency than VLAs.
The geometric means of VLA and WAM latencies are 2.4$\times10^2$~ms and 1.3$\times10^3$~ms, respectively.
Nevertheless, the latency distributions of VLAs and WAMs overlap considerably.
This shows that inference latency depends not only on the inference workflow but also on individual model architectures.

Moreover, despite the increased compute power of Thor, the inference speedup over Orin ranges from only $1.3\times$ to $3.6\times$ across the 14 models that can execute on both platforms.
This result motivates a deeper investigation into the computational characteristics of VLAs and WAMs to understand the underlying performance bottlenecks and their implications for future hardware architectures.

\subsection{Execution Breakdown}
\label{sec:ch:exec}

\begin{figure}[t]
    \centering
    \includegraphics[width=1\columnwidth]{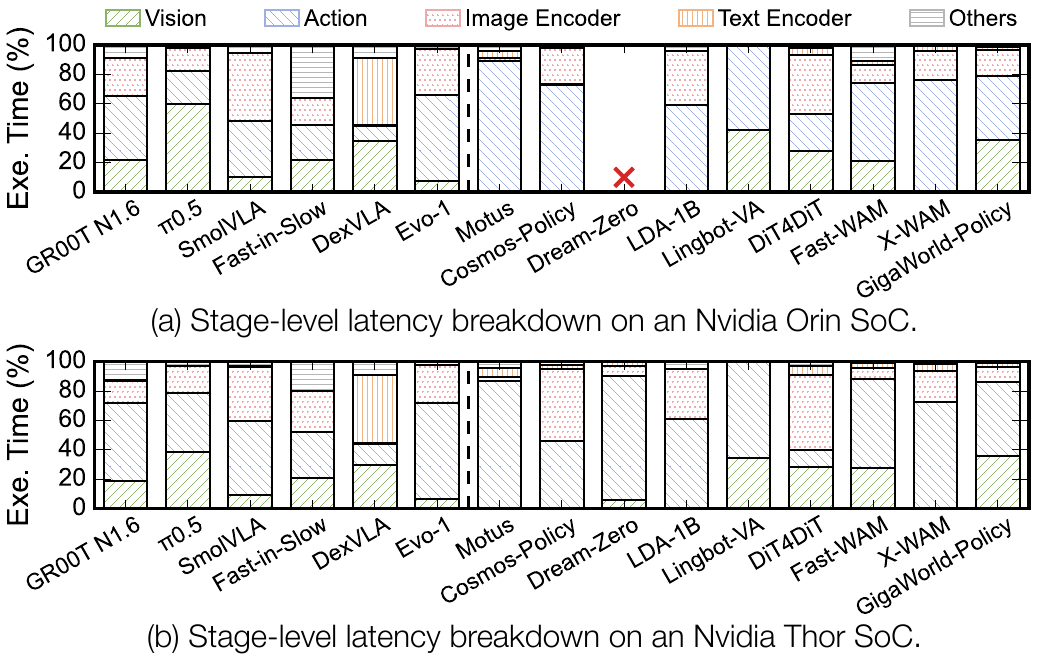}
    \caption{Stage-level inference latency breakdown of VLA and WAM models on two Nvidia SoCs, Orin and Thor.
    Each bar shows the percentage of total inference latency spent in each stage.
    Dashed lines separate VLA and WAM models.}
    \label{fig:stage_breakdown}
\end{figure}

To understand the sources of inference latency, we break down the execution of VLAs and WAMs into five stages: \textit{image encoding}, \textit{text encoding}, \textit{vision backbone}, \textit{action backbone}, and \textit{others}.
\Fig{fig:stage_breakdown} shows the latency breakdown across models on Orin and Thor.

\para{Latency.}
Despite the diverse model architectures and inference workflows, vision and action backbones together account for 69.1\% of the overall inference latency.
For VLAs, the execution time distribution varies across models.
For instance, the vision backbone dominates the execution time of $\pi_{0.5}$ on Orin, while the action backbone dominates the execution time of several other models.
For WAMs, action backbones generally constitute the major performance bottleneck, taking 59.8\% of the total execution time.
Nevertheless, input encoding also takes non-trivial time (22.6\%).

Comparing the execution time distributions across the two mobile platforms, we show that the dominant stages are similar.
This shows that, despite the diversity of model architectures and inference workflows, accelerating vision and action backbones is critical to improving the overall inference performance of embodied AI.

\begin{figure}[t]
    \centering
    \includegraphics[width=1\columnwidth]{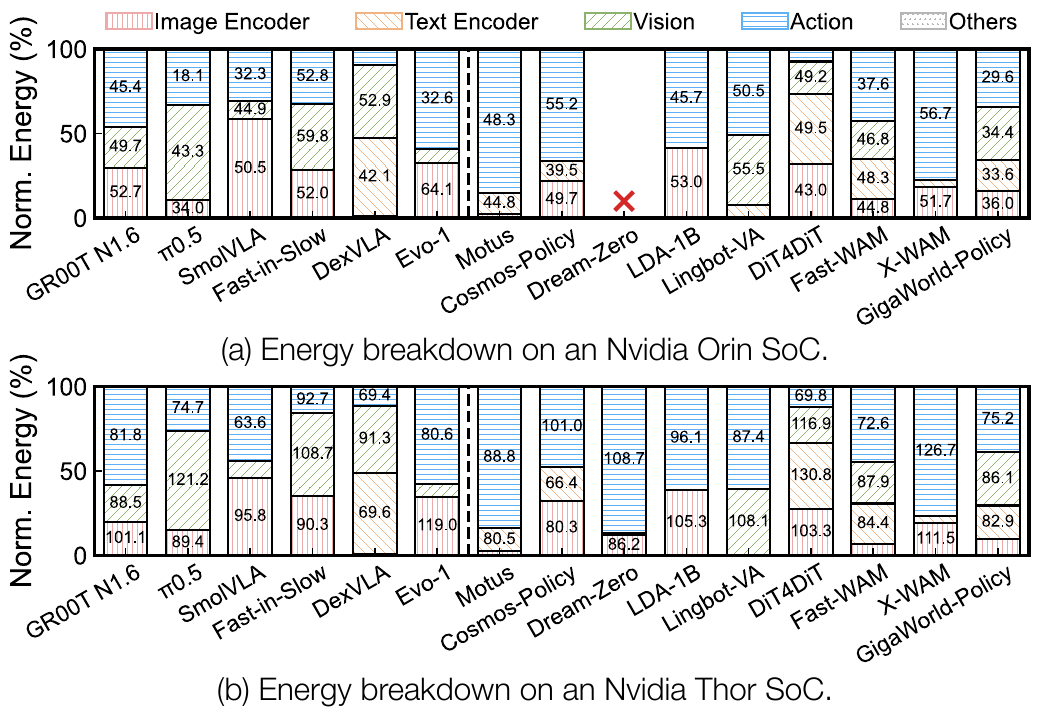}
    \caption{Stage-level energy breakdown of VLA and WAM models on Orin and Thor SoCs. Stacked bars show each stage's share of the model's total measured energy. In-bar values show average power (W) during the corresponding stage.}
    \label{fig:energy_breakdown}
\end{figure}

\para{Energy Breakdown.}
\Fig{fig:energy_breakdown} further shows the stage-level energy consumption of VLAs and WAMs on Orin and Thor.
Similar to the latency breakdown, the vision and action backbones together take 66.5\% and 68.6\% of the total energy on average across models on Orin and Thor, respectively.
However, the energy distribution does not always follow the latency distribution due to variations in power consumption across stages.
% Overall, these results show the importance of optimizing both vision and action backbones to improve the performance and energy efficiency of embodied AI.

To further identify the underlying computational bottlenecks within these stages, we next investigate the operator-level execution breakdown across different stages.

\subsection{Operation-Level Breakdown}
\label{sec:ch:ops}

\begin{figure}[t]
    \centering
    \includegraphics[width=1\columnwidth]{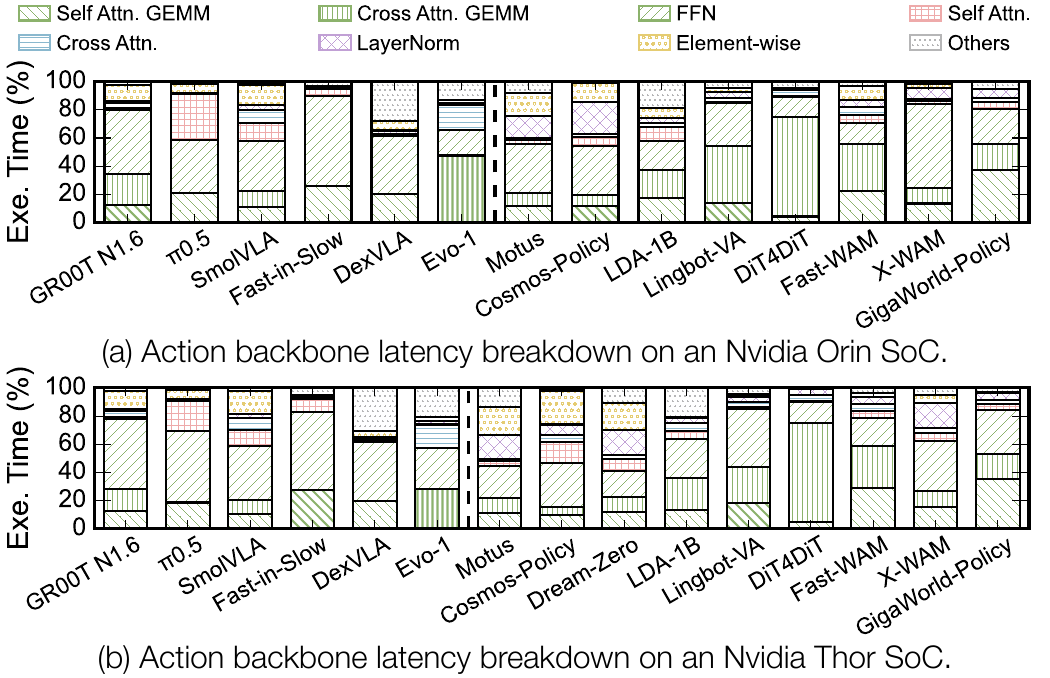}
    \caption{Operator-level latency breakdown of the action backbone on two Nvidia SoCs, Orin and Thor. Despite the diverse architectures of VLAs and WAMs, GEMM operations dominate the execution time of action backbones.}
    \label{fig:action_latency_breakdown}
\end{figure}

\para{Action Backbone.}
\Fig{fig:action_latency_breakdown} shows the operator-level execution breakdown of the action backbone.
As shown in \Fig{fig:action_latency_breakdown}, no single block dominates the overall execution due to the diverse architectures of VLAs and WAMs.
Despite that, the general matrix-matrix multiplication (GEMM) operations, including operations in self-attention, cross-attention, and feed-forward network (FFN), dominate the execution time of action backbones on both Orin and Thor.
On average, GEMM takes 70.8\% and 67.0\% of the action backbone execution time on Orin and Thor, respectively.
Meanwhile, these GEMM operations are activation-weight GEMMs and run primarily on GPU tensor cores.
Moreover, despite the substantial increase in compute capability from Orin to Thor, GEMMs remain the dominant bottleneck in most models.
These results show the importance of efficient GEMM execution for accelerating embodied AI workloads.

\begin{figure}[t]
    \centering
    \includegraphics[width=1\columnwidth]{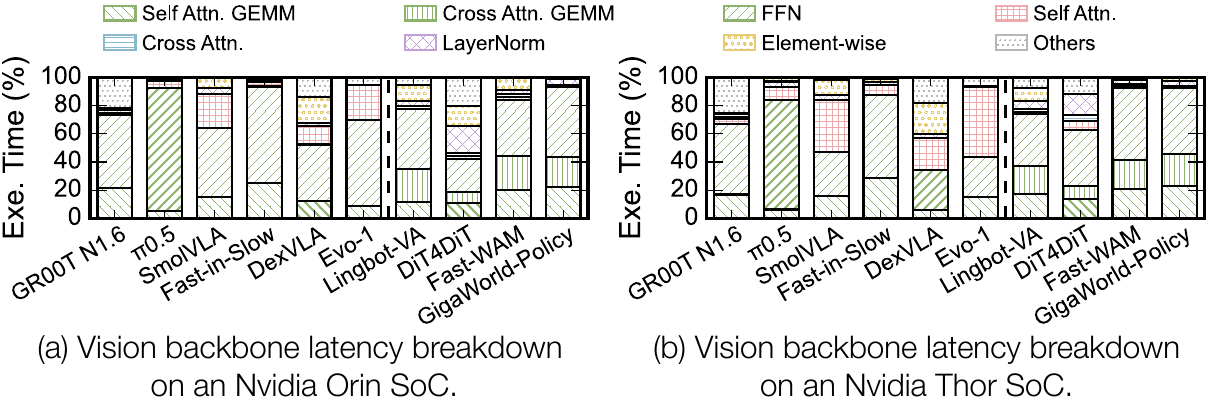}
    \caption{Operator-level latency breakdown of the vision backbone on two Nvidia SoCs, Orin and Thor. GEMM operations remain the execution time of vision backbones.}
    \label{fig:vision_latency_breakdown}
\end{figure}

\para{Vision Backbone.}
\Fig{fig:vision_latency_breakdown} shows the operator-level execution breakdown of the vision backbones on Orin and Thor.
Note that, not all models show a standalone vision backbone, as some models adopt a unified backbone that integrates vision and action models.
Here, we attribute the unified backbone's execution time to the action backbone instead.
Similar to the action backbones, GEMM operations collectively dominate the execution time of vision backbones in most models on both platforms.
On average, GEMM takes 74.3\% and 68.6\% of the vision backbone execution time on Orin and Thor, respectively.
Together with the action backbone breakdown, the inference performance is largely dominated by GEMMs.

\begin{figure}[t]
    \centering
    \includegraphics[width=1\columnwidth]{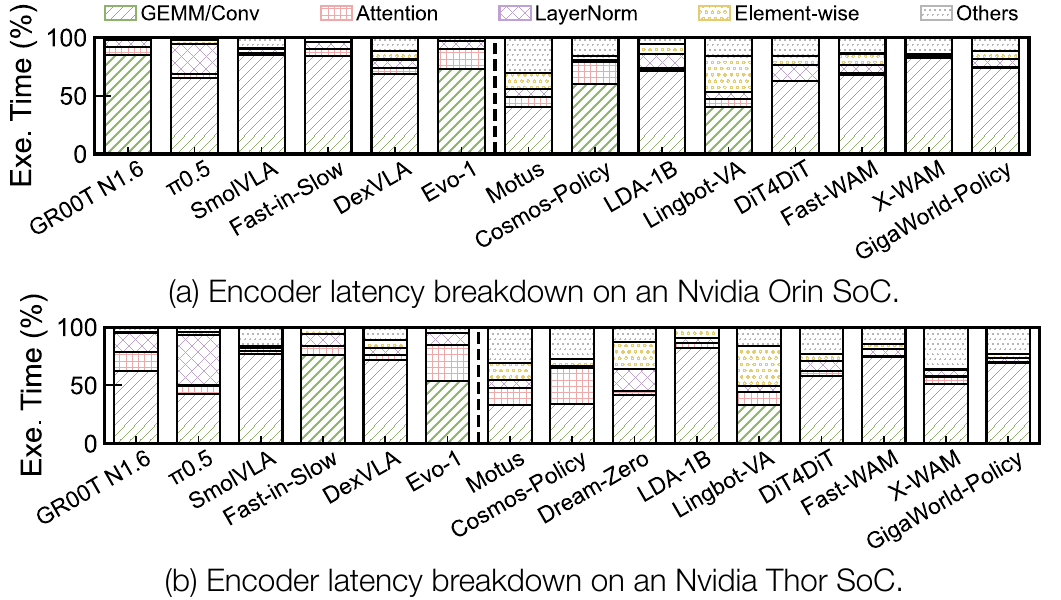}
    \caption{Operator-level latency breakdown of the image and text encoders on two Nvidia SoCs, Orin and Thor.}
    \label{fig:encoder_latency_breakdown}
\end{figure}

\para{Encoders.}
Lastly, \Fig{fig:encoder_latency_breakdown} shows the operator-level execution breakdown of the image and text encoders on Orin and Thor.
Similar to the vision and action backbones, GEMM operations dominate the encoder execution time in most models on both platforms.
However, as shown in \Fig{fig:stage_breakdown}, image and text encoding generally account for a smaller fraction of the end-to-end inference latency (20.6\% and 4.9\%) than vision and action backbones.
Thus, despite the predominance of GEMM operations within the encoders, their contribution to the end-to-end inference is limited.
Therefore, our subsequent analysis primarily focuses on GEMM operations within the vision and action backbones, which are the major bottlenecks.

\vspace{1pt}
\PBox{\textbf{Insight 1:} \textit{Despite various inference workflows, VLAs and WAMs share a common computational bottleneck: activation--weight GEMMs in their vision and action backbones.}}
\vspace{1pt}

\subsection{Bottleneck Analysis}
\label{sec:ch:roofline}

\begin{figure}[t]
    \centering
    \includegraphics[width=1\columnwidth]{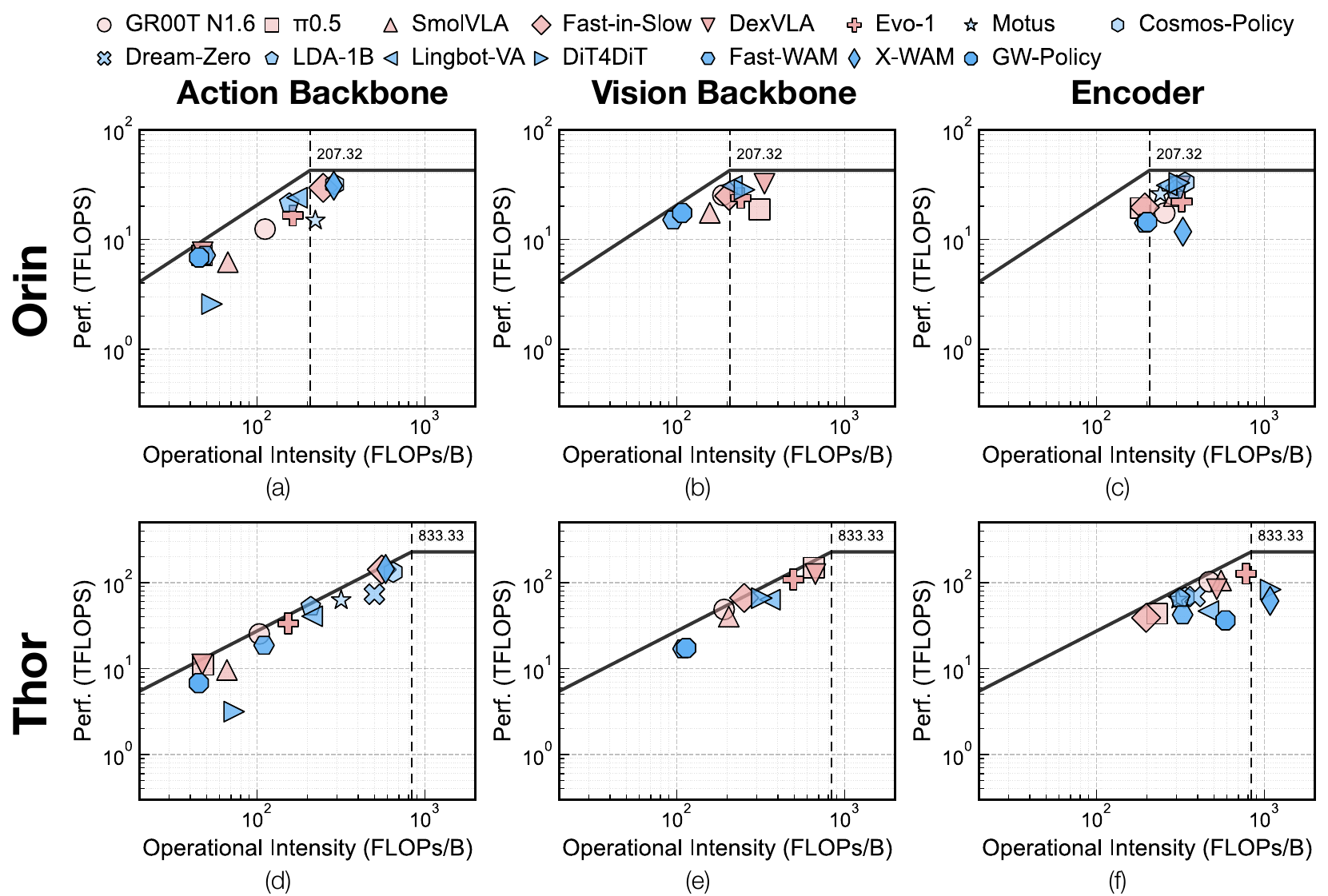}
    \caption{Roofline analysis of VLA and WAM models on NVIDIA Orin (top row) and Thor (bottom row). 
    Columns correspond to the encoder, vision backbone, and action backbone, respectively.
    Solid lines indicate the hardware rooflines, and vertical dashed lines mark the ridge points.}
    \label{fig:roofline}
\end{figure}

In \Sect{sec:ch:exec}, we have identified GEMMs as the dominant operators in both the vision and action backbones.
Here, we conduct a roofline analysis to understand their underlying performance bottlenecks.
\Fig{fig:roofline} gives the roofline analysis of the encoders, vision backbones, and action backbones of VLAs and WAMs on Orin and Thor.
For each computational stage, we identify the top-3 operators with the highest execution latency and calculate their average operational intensity weighted by their latency,
\begin{equation}
    \overline{I}_{s} =
    \frac{\sum_{i \in \mathcal{T}_s} t_i I_i}
         {\sum_{i \in \mathcal{T}_s} t_i},
    \label{eq:weighted_intensity}
\end{equation}
where $\mathcal{T}_s$ denotes the set of the top-3 most time-consuming operators in stage $s$, and $t_i$ and $I_i$ are the execution latency and operational intensity of operator $i$, respectively.
Each marker in \Fig{fig:roofline} represents the averaged computational intensity of a particular stage rather than an individual operator.

The roofline ridge point, which separates the memory-bound and compute-bound regions, is defined as,
\begin{equation}
    I_{\mathrm{ridge}} = \frac{P_{\mathrm{peak}}}{B_{\mathrm{peak}}},
    \label{eq:ridge_point}
\end{equation}
where $P_{\mathrm{peak}}$ and $B_{\mathrm{peak}}$ denote the peak computational throughput and memory bandwidth of the underlying hardware, respectively.

\para{Roofline Characterization.}
On Orin, different stages of VLAs and WAMs exhibit diverse workload characteristics.
As shown in \Fig{fig:roofline}a to \Fig{fig:roofline}c, their operational intensities are distributed on both sides of the ridge point.
Although VLAs and WAMs have different inference workflows, they show no clear distinction in operational intensity relative to the hardware roofline.
Instead, both paradigms exhibit considerable variations across models and stages.
In particular, action backbones exhibit a wider range of operational intensities than vision backbones and encoders, with several models residing well within the memory-bound region even on Orin.

On Thor, the operational intensities of most computational stages fall below the ridge point.
Specifically, the major bottlenecks, action and vision backbones, reside in the memory-bound region, regardless of VLAs or WAMs.
From Orin to Thor, the roofline ridge point increases from 207.3 to 833.3 FLOPs/Byte, representing an approximately $4\times$ increase.
Thus, even computational stages that reside in the compute-bound region on Orin can become memory-bound on Thor.
The memory bandwidth limitation becomes a common architectural challenge for newer mobile architectures.

\begin{figure}[t]
    \centering
    \includegraphics[width=1\columnwidth]{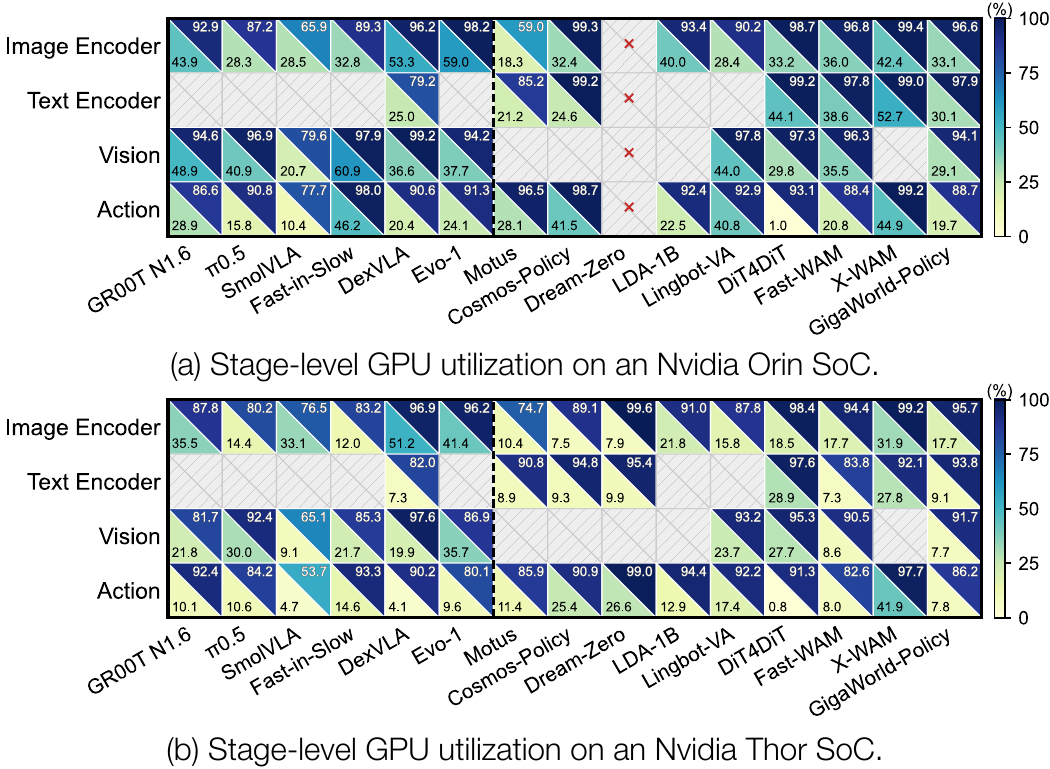}
    \caption{Stage-level SM and tensor-pipeline activity of VLA and WAM models on Nvidia Orin and Thor SoCs.
    Within each cell, the upper-right and lower-left triangles show SM activity and tensor pipeline activity, respectively.
    Hatched regions denote non-applicable measurements.}
    \label{fig:sm_utilization}
\end{figure}

\para{Compute Resource Utilization.}
We further analyze GPU resource utilization by measuring SM activity and tensor pipeline activity, as shown in \Fig{fig:sm_utilization}.
Despite the diverse inference workflows of VLAs and WAMs, most computational stages show high SM activity but lower tensor pipeline activity.
Particularly, on Orin, the average SM activities of the action and vision backbones are 91.8\% and 94.8\%, respectively.
However, their average tensor pipeline activities are only 26.1\% and 38.4\%, respectively.
Similarly, on Thor, the SM activities remain high while tensor pipeline activities decrease to 12.8\% and 20.6\%, respectively.
These results show that high SM activity does not translate into effective utilization of the available tensor compute resources.
Together with roofline analyses, these results indicate that low tensor compute utilization stems primarily from limited bandwidth rather than insufficient parallelism.

\vspace{1pt}
\PBox{\textbf{Insight 2:} \textit{Both VLAs and WAMs exhibit predominantly memory-bound execution across their vision and action backbones .}}
\vspace{1pt}
\section{The Growing Memory Wall}
\label{sec:mem}

\Sect{sec:ch} shows the common memory bottleneck across VLAs and WAMs.
In this section, we investigate the underlying causes of this memory bottleneck and examine how the scaling of embodied AI models and edge SoCs may further affect the memory bottleneck.

\subsection{Limited Weight Reuse in GEMMs}
\label{sec:mem:reuse}

\para{GEMM Operational Intensity.}
To understand the underlying cause of memory-bound execution, we can focus on the dimensions of GEMMs within the action and vision backbones.
A typical activation-weight GEMM can be expressed as,
\begin{equation}
    Y_{M \times N} = A_{M \times K} W_{K \times N},
\end{equation}
where $A$ and $W$ are the activation and the model weight, respectively, $M$ denotes the token dimension, and $K$ and $N$ denote the input and output channel dimensions, respectively.
Assuming that each matrix element occupies $b$ bytes and each matrix is loaded once across the memory interface, the operational intensity of the GEMM can be expressed as,
\begin{equation}
I_{\mathrm{GEMM}} = \frac{2MKN}{b(MK+KN+MN)}.
\label{eq:GEMM_intensity}
\end{equation}

\para{Limited Weight Reuse.}
However, in existing VLAs and WAMs, the dominant GEMMs show much smaller token dimensions relative to their input and output channel dimensions.
When $M \ll K, N$, weight loading dominates the memory traffic, and the operational intensity can be approximated as, $I_{\mathrm{GEMM}} \approx \frac{2M}{b}.$
In this case, the operational intensity is primarily determined by the token dimension, $M$.
Thus, short token sequences limit weight reuse, i.e., a large amount of weight data is required for little computation.

To fully exploiting the peak compute throughput, it requires the operational intensity to reach the hardware ridge point.
Based on \Eqn{eq:GEMM_intensity}, we show that the effective token dimension needs to reach:
\begin{equation}
    M \geq \frac{bP_{\mathrm{peak}}}{2B_{\mathrm{peak}}},
    \label{eq:required_tokens}
\end{equation}
where $P_{\mathrm{peak}}$ and $B_{\mathrm{peak}}$ denote the peak computational throughput and memory bandwidth, respectively.
For 16-bit GEMMs, the minimum token dimensions for Orin and Thor are roughly 208 and 834, respectively.
This result shows that the memory bottleneck of embodied AI depends on two factors: model input characteristics and the underlying hardware.
We next examine how these two factors evolve with the scaling of models and mobile SoCs.

\subsection{Asymmetric Scaling of Models and Hardware}
\label{sec:mem:scale}

\begin{figure}[t]
    \centering
    \includegraphics[width=1\columnwidth]{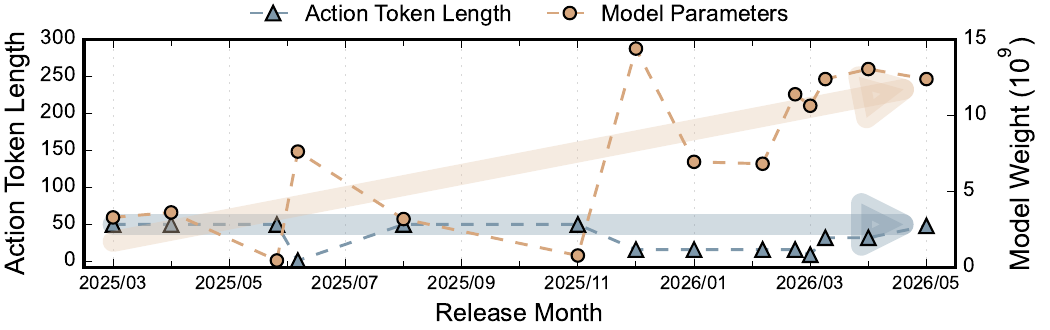}
    \caption{Asymmetric scaling of model parameters and action-token lengths across VLA and WAM models. More recent models generally have larger parameter counts, while action-token lengths remain at or below 50.}
    \label{fig:model_scaling}
\end{figure}

\Sect{sec:mem:reuse} shows that the operational intensity of GEMMs in VLAs and WAMs is primarily determined by the token dimension, whereas the existing token dimension is far from the required operational intensity to fully exploit the available computational throughput.
To support future embodied AI workloads, we next examine how these factors evolve with the scaling of models and mobile SoCs.

\para{Asymmetric Model Scaling.}
\Fig{fig:model_scaling} shows the evolution of model parameters and action token lengths across VLAs and WAMs.
Overall, more recent models generally have larger backbones, with several exceeding 10 billion parameters.
In contrast, action token lengths consistently remain at around 50 over the years with no obvious growth.
As discussed in \Sect{sec:mem:reuse}, limited token dimensions restrict the weight reuse whereas increasing model weights leads to greater weight traffic.
Thus, future embodied AI models will impose increasing demands on memory systems with no corresponding improvement in weight reuse.

\begin{figure}[t]
    \centering
    \includegraphics[width=1\columnwidth]{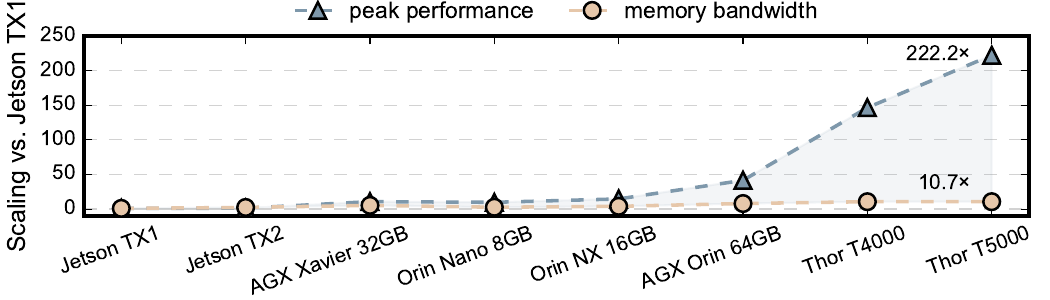}
    \caption{Scaling of peak dense FP16/BF16 compute throughput and memory bandwidth across Nvidia edge GPUs over years, normalized to Jetson TX1. The gap between compute and memory bandwidth is widening.}
    \label{fig:edge_gpu_scaling}
\end{figure}

\para{Asymmetric Hardware Scaling.}
Meanwhile, compute throughput and memory bandwidth of edge SoCs~\cite{franklin2017jetson, nvidiajetsoncompare, orinsoc, nvidia2024orinmodes, thorsoc, maheshwari2025introducing, nvidia2026thormodes} exhibit substantially different scaling trends.
In \Fig{fig:edge_gpu_scaling}, from Jetson TX1~\cite{franklin2015jetson} to Thor~\cite{thorsoc}, peak dense 16-bit floating-point compute throughput increases by $222.2\times$, whereas memory bandwidth increases by only $10.7\times$.
This asymmetric scaling results in an approximately $20.8\times$ increase in the hardware compute-to-bandwidth ratio.

While advances in process technology enable higher transistor density and greater computational parallelism, off-chip memory bandwidth benefits less directly from transistor scaling~\cite{gholami2024ai, zhang2015heterogeneous}.
Specifically, memory bandwidth scaling is constrained by memory PHYs, physical I/O density, and per-pin data rates~\cite{jung2021dynamic, dutoit2013integration}.
Moreover, package interconnects and PCB routing resources do not scale proportionally with logic technology~\cite{stanley2011pinned, zhang2015heterogeneous}.
Thus, conventional 2D SoC scaling alone is insufficient to sustain proportional growth in compute throughput and memory bandwidth.

\para{Summary.}
Together, these two asymmetric scaling trends exacerbate the memory wall of embodied AI: growing model weights increase memory traffic, while limited token lengths and increasing hardware compute throughput further widen the gap between operational demands and hardware capacities.
Thus, future embodied AI architectures must take memory bandwidth scaling into consideration rather than focus on compute-centric scaling alone.

\vspace{1pt}
\PBox{\textbf{Insight 3:} \textit{Model and hardware scaling will jointly further exacerbate the memory wall of VLAs and WAMs on future architectures.}}
\vspace{1pt}
\section{Rethinking Model Optimizations}
\label{sec:opti}

As discussed in \Sect{sec:mem}, the growing memory wall limits the performance gains from scaling compute for embodied AI workloads.
In this section, we examine recent optimization techniques for diffusion models and LLMs, and discuss their potential to reduce computation and memory traffic in VLAs and WAMs.
We then characterize the inherent temporal redundancy in embodied AI and examine its potential opportunities for efficient inference.

\subsection{Revisiting Existing Techniques}
\label{sec:opti:why}

Here, we consider three widely explored optimization techniques for LLMs and diffusion models: \textit{attention sparsity}, \textit{model quantization}, and \textit{temporal similarity}.

\para{Attention Sparsity.}
This technique has been widely explored to alleviate the quadratic computational overhead of attention~\cite{ham2021elsa, lu2021sanger, qu2022dota, li2024asadi, wang2026pade, xiang2026peco, miao2026kaleido}.
However, as shown in our execution breakdown in \Sect{sec:ch:exec}, attention computation accounts for a small fraction of the end-to-end latency across VLAs and WAMs.
The dominant bottleneck, GEMMs, remains largely unaffected by attention sparsification.
Thus, attention sparsity alone offers limited opportunities for end-to-end acceleration in VLAs and WAMs.

\para{Model Quantization.}
Model quantization improves inference efficiency by reducing the numerical precision of model parameters and intermediate activations~\cite{xu2026qvla, song2026vqvla, akbari2026q}.
Quantizing both weights and activations reduces the off-chip memory traffic while also enabling higher compute throughput through low-precision arithmetic~\cite{xiao2023smoothquant, guo2023olive, lee2024tender}.
However, the increased compute throughput also raises the roofline ridge point, offsetting the improvement in operational intensity.
These workloads still preserve the memory-bound characteristics.
While weight-only quantization can more directly alleviate the memory bottleneck, weight-only quantization has been extensively studied~\cite{lin2024awq,liu2025vq,mo2025lut} and does not leverage the unique characteristics of VLA and WAM.
Thus, we consider it a complementary optimization and focus our subsequent investigation on exploiting temporal similarity.

\para{Temporal Similarity.}
Here, the temporal similarity we consider is more broadly defined, i.e., \textit{frame-wise similarity} across consecutive input activations and \textit{timestep similarity} across successive diffusion timesteps.
Prior studies have exploited frame-wise similarity to accelerate embodied AI inference~\cite{xu2025vla, liu2026deltoris} and timestep similarity to accelerate diffusion model inference~\cite{ma2024deepcache, kim2025ditto, kong2024cambricon}.
Both forms of similarity provide opportunities to eliminate redundant arithmetic operations in the dominant weight-activation GEMMs through differential computing.
Moreover, differential computing can preserve the original model parameters and avoid accuracy degradation induced by approximation or quantization.

Among these, temporal similarity is particularly promising as it exploits the inherent temporal redundancy in VLA and WAM to directly reduce computation.
We next characterize both types of temporal similarity and examine their effectiveness.

\subsection{Temporal Similarity in Embodied AI}
\label{sec:opti:temp}

\begin{figure}[t]
    \centering
    \includegraphics[width=1\columnwidth]{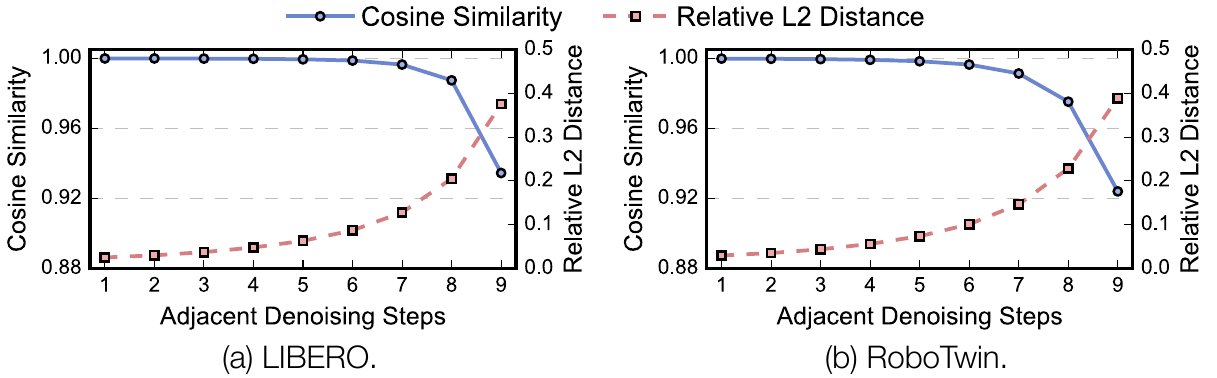}
    \caption{Temporal similarity of action latents across adjacent timesteps in Fast-WAM on (a) LIBERO and (b) RoboTwin.}
    \label{fig:fast_wam_step_sim}
\end{figure}

Next, we show the temporal correlation in embodied AI workloads and its potential for reducing redundant computation.
Specifically, we examine both \textit{timestep similarity} and \textit{frame-wise similarity}.

Note that, many diffusion-based VLAs and WAMs use different diffusion timesteps between their vision and action backbones~\cite{black2025pi, shukor2025smolvla, guo2026unified, yuan2026fast}.
During inference, the vision backbone of some models executes each vision backbone in a single forward pass, while the action backbone iteratively refines an action chunk across multiple timesteps.
Thus, the vision backbone can exploit only frame-wise similarity across consecutive observations, whereas the action backbone can also exploit timestep similarity across timesteps.
Here, we select Fast-WAM~\cite{yuan2026fast} as a representative example to characterize both forms of temporal similarity and evaluate them under two robotic benchmarks, LIBERO~\cite{liu2023libero} and RoboTwin~\cite{chen2026robotwin}.

\para{Timestep Similarity.}
\Fig{fig:fast_wam_step_sim} shows the temporal similarity of action latents across adjacent denoising timesteps in Fast-WAM.
Overall, the timestep similarity is high across both benchmarks, particularly at the early timesteps.
However, as denoising progresses, cosine similarity gradually decreases.
Meanwhile, the relative $\ell_2$ distance increases from 0.025 to 0.38 on LIBERO and from 0.030 to 0.39 on RoboTwin.
These results show high temporal redundancy across denoising timesteps.

\begin{figure}[t]
    \centering
    \includegraphics[width=1\columnwidth]{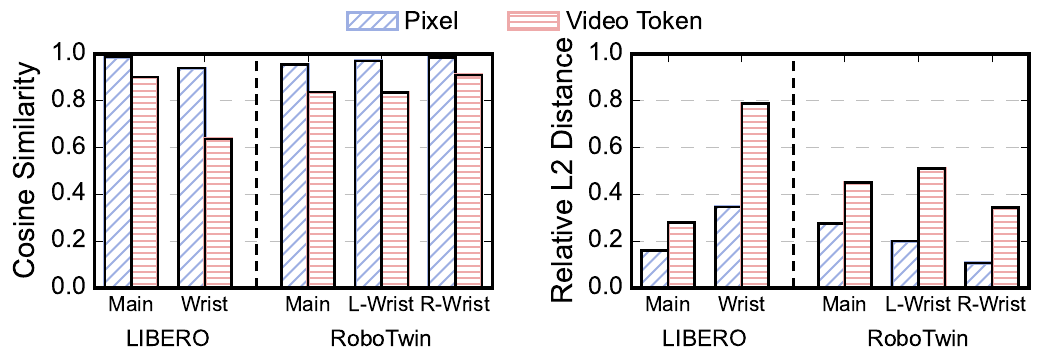}
    \caption{Frame-level temporal similarity in Fast-WAM.}
    \label{fig:fast_wam_frame_sim}
\end{figure}

\para{Frame-Wise Similarity.}
\Fig{fig:fast_wam_frame_sim} shows the frame-wise similarity at both the pixel and video-token levels.
At the pixel level, the similarity is high across different camera views, with cosine similarity ranging from 0.94 to 0.99.
However, such similarity drops after encoding visual observations into latent tokens, with cosine similarity ranging from 0.64 to 0.91.
The similarity in latent space varies across camera views.
For instance, on LIBERO, the main camera shows a high cosine similarity, whereas the wrist camera shows a lower similarity of 0.64.
Overall, substantial temporal redundancy persists in latent representations across consecutive frames, although frame-wise similarity is generally lower than timestep similarity.

Both forms of temporal similarity provide opportunities to reduce redundant computation through differential computing~\cite{liu2026deltoris, kim2025ditto, kong2024cambricon}.
However, differential computing introduces additional memory accesses to load previous activations and reconstruct full activations for executing nonlinear operations~\cite{liu2026deltoris, kim2025ditto}.
Meanwhile, differential computing leaves model weight traffic largely unchanged.
Thus, reduced computation and increased memory traffic further lower operational intensity, potentially degrading the inference performance of already memory-bound VLAs and WAMs.

\vspace{1pt}
\PBox{\textbf{Insight 4:} \textit{Exploiting temporal similarity can potentially increase latency by reducing compute while increasing memory traffic.}}
\vspace{1pt}
\section{Implications for Future Architectures}
\label{sec:arch}

\begin{figure}[t]
    \centering
    \includegraphics[width=\columnwidth]{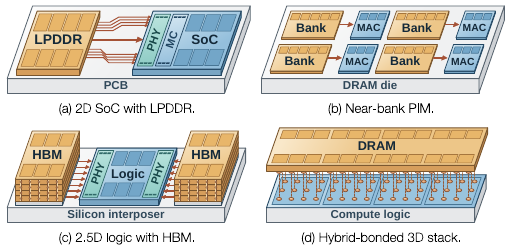}
    \caption{Different architectural alternatives.
    Orange and blue denote DRAM and compute logic, respectively.}
    \label{fig:arch_types}
\end{figure}

Given the scaling trends of embodied AI workloads and edge SoCs in \Sect{sec:mem:scale}, as well as the potential optimization opportunities in \Sect{sec:opti}, we next examine the existing memory architectures and discuss promising directions for future architectures.

\para{Conventional 2D SoCs.}
As shown in \Fig{fig:roofline}, the dominant GEMMs in both VLAs and WAMs are already memory-bound on conventional 2D SoCs.
This bottleneck is likely to become more pronounced as both workloads and hardware evolve (\Sect{sec:mem:scale}).
On the workload side, model sizes grow rapidly while token lengths remain relatively short, limiting weight reuse.
Meanwhile, compute throughput continues to scale much faster than off-chip memory bandwidth (\Fig{fig:edge_gpu_scaling}).
Moreover, exploiting temporal correlation can further reduce operational intensity, as it eliminates redundant computation without proportionally reducing weight traffic.
Together, these trends suggest that conventional 2D SoCs with off-chip LPDDR are ill-suited for embodied AI inference.

\para{Processing-in-Memory (PIM).}
Prior work has exploited the high internal bandwidth of DRAM to accelerate LLM decoding~\cite{seo2024ianus, heo2024neupims, li2024specpim, gu2025pim}.
However, area and power constraints on the DRAM die limit how much compute near-bank PIM can provide per unit of bandwidth~\cite{he2020newton}.
This compute-bandwidth balance is well suited to LLM decoding with one batch size, where each weight is only used once per decoding step~\cite{seo2024ianus, heo2024neupims}.
The resulting operational intensity is around 1~FLOP/byte, close to the ridge point of near-bank PIM designs~\cite{li2025h2llm}.
In contrast, the vision and action backbones of VLAs and WAMs often reuse each weight across multiple tokens (\Sect{sec:mem:reuse}).
The GeMM computations in VLAs and WAMs can thus be memory-bound on edge GPUs yet compute-bound on these PIM designs.
Mapping both backbones entirely to PIM could therefore increase end-to-end latency due to the limited compute power of PIMs.

\para{2.5D Integration with HBM.}
Another option is a conventional 2.5D design that places high-bandwidth memory (HBM) stacks alongside a dedicated logic die on a silicon interposer, as shown in \Fig{fig:arch_types}c.
The wide HBM interfaces provide much higher bandwidth than LPDDR while preserving the compute capacity of the logic die.
However, scaling this bandwidth further is challenging.
First, each additional HBM stack requires space along the edge of the logic die, often referred to as the \textit{die shoreline}~\cite{smith2024realizing, ou2025optically, an2026memory}.
At a fixed die size, the available die perimeter limits how many stacks can connect directly to the logic die.
As we scale up a die of a given shape, its perimeter grows more slowly than its compute area.
Second, power further limits how much of this bandwidth an edge device can sustain.
While HBM provides higher bandwidth, it can also consume much more power than conventional DDR and LPDDR~\cite{li2018performance}.
Such power overhead is challenging for mobile devices, where memory and compute share a limited power budget.
Together, these constraints motivate a memory interface that can extend across the face of the logic die and transfer weights at a lower energy per bit.

\para{3D Integration with Hybrid Bonding.}
The discussion so far shows that embodied AI workloads require both sufficient compute throughput and scalable, energy-efficient memory bandwidth.
A promising approach is to stack DRAM directly on a logic die through hybrid bonding (\Fig{fig:arch_types}d), as explored in prior work~\cite{li2025h2llm}.
Like conventional PIM architectures, hybrid bonding provides high memory bandwidth while allowing more compute resources on the logic die.
Compared with 2.5D integration with HBM, the shorter vertical interconnects further reduce parasitic capacitance and thus the per-bit energy~\cite{bai2020stacked}.
Moreover, vertical interconnects enable better bandwidth scalability and alleviate the die shoreline constraint.
Together, these advantages make hybrid-bonded 3D architectures well suited to embodied AI inference.

\begin{figure}[t]
    \centering
    \includegraphics[width=1\columnwidth]{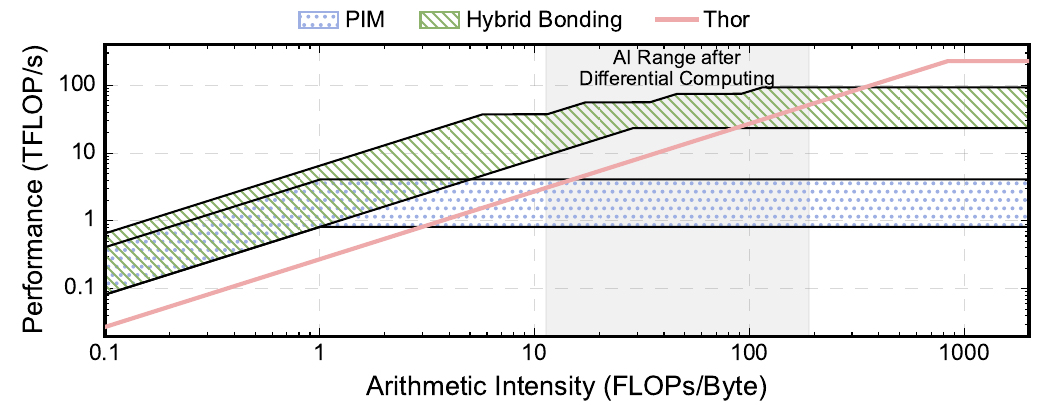}
    \caption{Roofline comparison of PIM, hybrid bonding, and Jetson AGX Thor.}
    \label{fig:arch_roofline}
\end{figure}

\para{Roofline Comparison.}
To further quantify the performance potential of different architectures, we compare their rooflines in \Fig{fig:arch_roofline}.
The gray region shows the range of operational intensities of embodied AI workloads~\cite{nvidia2025groot16, black2025pi05, shukor2025smolvla, chen2025fast, wen2025dexvla, lin2025evo, bi2026motus, kim2026cosmos, ye2026world, lyu2026lda, li2026causal, ma2026dit4dit, yuan2026fast, guo2026unified, ye2026gigaworld} in \Sect{sec:ch} after applying differential computing.
Even after eliminating redundant computation, the operational intensities of these workloads remain much higher than the ridge points of conventional PIM architectures.
Meanwhile, these operational intensities are also below the ridge point of Thor.
Thus, hybrid-bonded 3D architectures provide a good trade-off between compute throughput and memory bandwidth.
These results show that hybrid-bonded 3D integration is particularly well suited to embodied AI inference, even as algorithmic optimizations further reduce compute demands.

\vspace{1pt}
\PBox{\textbf{Insight 5:} \textit{Among the architectures, hybrid-bonded 3D integration is best suited for embodied AI inference, as it combines high compute throughput with scalable, energy-efficient memory bandwidth.}}
\vspace{1pt}
\section{Related Work}
\label{sec:related}

\para{VLA and WAM Acceleration.}
Existing work primarily reduces model inference latency by reusing features across observations~\cite{xu2025vla, liu2026realtimewam} or sparsely selecting tokens ~\cite{yang2025efficientvla, xie2026sparse}.
For instance, MARS~\cite{zuo2026mars} reuses predicted visual representations across queries, while ReActWAM~\cite{guo2026reactwam} uses cached features to skip denoising steps.
Other approaches leverage quantization to reduce the volume of weight transfers~\cite{xu2026qvla, song2026vqvla, akbari2026q}.
Recent hardware-software co-design efforts~\cite{kim2025ditto, liu2026deltoris} have demonstrated the potential of differential computing to exploit temporal redundancy.
However, how to translate such computational savings into end-to-end speedups on existing mobile SoCs remains an open question.

\para{Architectural supports for Embodied AI.}
To translate algorithmic optimizations into actual performance gains, recent studies have designed dedicated architectures to address both computational and memory bottlenecks.
For instance, Zora~\cite{cheng2026efficient} accelerates retrieval for speculative decoding in autoregressive VLAs, while Deltoris~\cite{liu2026deltoris} exploits bit-level sparsity in diffusion-based VLAs.
To reduce weight transfers during denoising, EdgeDAE~\cite{chen2027edgedae} keeps small action experts' weights in on-chip FPGA memory, while others~\cite{geens2026hardware} vary weight precision across flow steps.
Other studies~\cite{wang2026scalable, seo2024ianus, heo2024neupims, wang2026vlapim} explore near-data processing with various software optimizations.
Our analysis highlights a limit to such offloading.
With sufficient weight reuse, a GEMM that is memory-bound on an edge GPU can become compute-bound on conventional near-bank PIM.
This motivates stacking DRAM on dedicated logic via hybrid bonding for embodied AI inference.

\para{Characterizing VLA and WAM Workloads.}
To understand the performance bottlenecks of embodied AI inference, recent studies have characterized VLA and WAM workloads across different hardware platforms~\cite{zhou2026characterizing, xu2026vlahwbench, chen2026wamjet}.
For instance, Jung et al.~\cite{jung2027beyond} show how tensor dimensions and hardware characteristics determine the performance bottlenecks of VLAs, while Vishwanathan et al.~\cite{vishwanathan2026characterizing} analyze the memory bottleneck of action backbones.
Other studies focus on the impact of inference latency on closed-loop task performance~\cite{wen2026vlalagbench, wu2026vlahil} and explore system-level optimization opportunities~\cite{li2026kercolle, xu2026embodied, su2026flashrt}.
Our work further envisions how the evolution of embodied AI models, hardware architectures, and inference optimizations collectively affects the memory bottleneck.
We show that the asymmetric scaling of models and hardware, coupled with emerging techniques for exploiting temporal redundancy, can further exacerbate the memory wall of embodied AI.
\section{Long-term Impact}
\label{sec:impact}

The recent emergence of robot-use agents (RUAs)~\cite{song2026emerge, wang2026native} and general-purpose agents, e.g., Skydive~\cite{openai2026skydive}, raises a vital question: will the envisioned architecture remain effective as embodied AI evolves?
Here, we believe so for two reasons.
First, some existing agentic frameworks~\cite{song2026emerge, gu2026harnesswam} delegate low-level action generation to specialized VLAs or WAMs.
The delegated tasks still preserve the same compute characteristics identified in this work.
Second, even if future agents directly generate robot commands, deploying their underlying LLMs or VLMs on mobile devices introduces similar memory bandwidth demands.
Thus, the high bandwidth and energy efficiency enabled by hybrid-bonded 3D integration remain advantageous over conventional 2D SoCs for future embodied AI.
\section{Conclusion}
\label{sec:conc}

In this paper, we characterize six VLAs and nine WAMs across two generations of mobile SoCs.
Despite the evolution from VLAs to WAMs, limited weight reuse leaves both model families predominantly memory-bound.
We further show that model scaling, hardware scaling, and emerging algorithmic optimizations can collectively exacerbate this memory bottleneck.
Looking ahead, we envision future embodied AI systems that seamlessly integrate high-level reasoning and real-time action generation.
Supporting this within a limited power budget calls for a fundamental rethinking of the compute-memory architecture.
We believe that hybrid-bonded 3D integration can be a promising step toward this vision.

\bibliographystyle{ACM-Reference-Format}
\bibliography{refs}

\end{document}